\documentclass[webpdf,modern,mediumone]{oup-authoring-template}
\newcommand{\societylogo}{}
\usepackage{fancyhdr}

\fancypagestyle{firstpage}{
    \fancyhf{}
    \fancyfoot[C]{\thepage}
    
}

\makeatletter
\def\ps@opening{%
  \def\@oddhead{}%
  \def\@evenhead{}%
  \def\@oddfoot{}%
  \def\@evenfoot{}%
}
\makeatother

\theoremstyle{thmstyleone}%
\theoremstyle{thmstyletwo}%
\theoremstyle{thmstylethree}%

\begin{document}

\journaltitle{}
\DOI{}
\copyrightyear{}
\pubyear{}
\vol{}
\issue{}
\access{}
\appnotes{}

\firstpage{1}

%\subtitle{Subject Section}

\title[]{Scoreboard pressure and batting performance in T20 cricket: A state-dependent DCCA approach}

\author[1]{Sudeep R. Bapat\ORCID{0000-0003-3787-1830}}
\author[2]{Parthiba Bandyopadhyay\ORCID{0009-0006-4925-7634}}
\author[3,$\ast$]{Neeraj Joshi\ORCID{0000-0001-9017-4255}}

\address[1]{\orgdiv{Shailesh J. Mehta School of Management}, \orgname{Indian Institute of Technology Bombay}, \orgaddress{\street{Powai}, \postcode{400076}, \state{Mumbai}, \country{India}}}
\address[2]{\orgdiv{Department of Humanities and Social Sciences}, \orgname{Indian Institute of Technology Delhi}, \orgaddress{\street{Hauz Khas}, \postcode{110016}, \state{New Delhi}, \country{India}}}
\address[3]{\orgdiv{Department of Mathematics}, \orgname{Indian Institute of Technology Delhi}, \orgaddress{\street{Hauz Khas}, \postcode{110016}, \state{New Delhi}, \country{India}}}

\corresp[$\ast$]{Corresponding author. \href{email:njoshi@maths.iitd.ac.in}{njoshi@maths.iitd.ac.in}}

%\editor{Associate Editor: Name}

%\FMAUBIO{\color{black!20}\rule{37pt}{37pt}\color{black}}{\author{Author Name.} This is sample author biography text for journals which include this element in the front matter. The values provided in the optional argument are meant for sample purposes. There is no need to include the width and height of an image in the optional argument for live articles. Check the journal's online author guidelines to see if this element is required.}

%\FMAUBIO{\color{black!20}\rule{37pt}{37pt}\color{black}}{\author{Author Name.}  This is sample author biography text in the front matter. The values provided in the optional argument are meant for sample purposes. There is no need to include the width and height of an image in the optional argument for live articles. This is sample author biography text for journals which include this element in the front matter. The values provided in the optional argument are meant for sample purposes. There is no need to include the width and height of an image in the optional argument for live articles. Check the journal's online author guidelines to see if this element is required.}

%\abstract{
%\textbf{Motivation:} .\\
%\textbf{Results:} .\\
%\textbf{Availability:} .\\
%\textbf{Contact:} \href{name@email.com}{name@email.com}\\
%\textbf{Supplementary information:} Supplementary data are available at \textit{Journal Name}
%online.}

\abstract{This study investigates the dynamic relationship between scoreboard pressure
and batting outcomes in Indian Premier League (IPL) run chases using
Detrended Fluctuation Analysis (DFA) and Detrended Cross-Correlation Analysis
(DCCA). Required run rate (RRR) is used as a measure of
scoreboard pressure, while runs scored and wicket occurrence represent
dimensions of batting response. We first examine long-range dependence and
scale-dependent cross-correlations at the franchise level. The analysis is
then extended by estimating DCCA coefficients within consecutive blocks defined by match conditions, characterized by innings phase, RRR, and
wickets remaining. Regression, bootstrap, spline, and segmented-regression
methods are subsequently used to examine how the resulting pressure wicket
dependence varies with the state of the chase. The results show that the
DCCA relationship between RRR and wicket occurrence is not static. Specifically, the initial negative pressure wicket association tends to weaken as RRR increases, with the RRR effect remaining stable under bootstrap resampling. Nonlinear analysis provides some evidence of further reduction at very high required run rates, although the estimated
breakpoint is subject to substantial uncertainty. Overall, the findings demonstrate that combining DCCA with match-state information provides a useful framework for characterizing evolving dependence structures in event-level sports data.} 


\maketitle
\thispagestyle{firstpage}

%\begin{epigraph}
%Epigraph text. Ximporem qui reperov idempedit modio. Bisto imagnatem quae aceptis
%nobitae quid eum rae adignis quias-sit vellacc uptatur sunt quis rentis eaquasit alia deliquam
%rec-to consed unt. Empor sum ratur ressimusdae. Nam fugiae.
%\source{Epigraph source}
%\end{epigraph}

\section{Introduction}
\label{sec:introduction}

Understanding how athletes and teams respond to increasing competitive
pressure is an important problem in sports analytics. Pressure need not
produce a one-sided improvement in performance. Experimental evidence shows
that sufficiently large stakes can impair performance
\citep{ariely2009large}, while field studies in professional sport document
performance deterioration in high-pressure situations
\citep{dohmen2008professionals, cao2011pressure, boheim2019choking}.
At the same time, the sports psychology literature suggests that ``choking under pressure" may arise due to several reasons, including changes in attention and concerns about self-presentation \citep{mesagno2017choking}. Related work on professional volleyball shows
that pressure may also produce relatively subtle performance declines even
when severe choking is not observed \citep{bozhinovgrote2019}. These findings
motivate the study of performance as a dynamically changing response to the
competitive environment rather than as a fixed characteristic of an athlete
or team.

Professional sport provides a particularly useful setting for studying such
relationships because it generates repeated high stakes decisions in
environments where actions, outcomes, and the prevailing state of play can
often be observed directly. Penalty-kick data have been used
to test strategic behavior among professional athletes
\citep{palacioshuerta2003professionals} and to examine whether professionals
choke when the importance of success or social pressure increases
\citep{dohmen2008professionals}. More recent work on penalty shootouts has
considered how cognitive biases and the ordering of attempts may influence
performance under pressure \citep{dasilva2024cognitive}. In basketball,
\citet{cao2011pressure} show that free-throw performance declines as game
situations become more pressurized, particularly when the score margin is
small and little time remains. Such studies show the value of
event level sporting data for investigating how performance changes with
the evolving state of competition.

T20 cricket provides an especially attractive setting for such
an analysis. During the second innings, the batting side faces a known
target while its available resources decline continuously in terms of both
deliveries and wickets. Statistical research on cricket has long recognized
the importance of jointly accounting for runs, overs, and wickets. For
example, resource based approaches to interrupted matches explicitly model
the changing value of overs and wickets, and adaptations of the
Duckworth--Lewis framework to T20 cricket demonstrate that the scoring and
resource structure of the shorter format differs from that of one-day
cricket \citep{bhattacharya2011duckworth}. There has been a growing quantitative research on competitive balance and performance across
formats in cricket \citep{mondal2023competitive}.

More directly relevant to the present study,
\citet{mallawaarachchi2024pressure} propose a pressure index specifically for the team batting second in T20 cricket. Their framework quantifies
pressure at each stage of a chase using RRR together with
the resources remaining and constructs an index that can be compared both
within and across matches. This work provides important evidence that
scoreboard pressure in a T20 chase can be represented quantitatively using
the evolving target requirement and batting resources. The objective of the
present study is different. Rather than constructing a scalar measure of
pressure itself, we take RRR as an observable measure of
scoreboard demand and investigate how the dependence structure
between this pressure variable and batting outcomes evolves during the
chase.

In a run chase, RRR changes after almost every
delivery and therefore provides a natural observable representation of the
mathematical demand imposed by the scoreboard. Its implications however
depend strongly on the accompanying match state. An RRR of eight with nine
wickets remaining early in an innings portrays a very different
competitive environment from an RRR of eight with only two wickets remaining
near the end. Thus, the relationship between scoreboard pressure,
runs scored, and wicket occurrence is inherently sequential and
state-dependent. The resulting series may also exhibit trends,
nonstationarity, and dependence across multiple time scales. Conventional
correlation coefficients that summarize association globally may therefore
provide an incomplete description of these dynamics.

DFA, introduced by
\citet{peng1994mosaic}, provides a framework for detecting scaling behavior
and long-range correlations in nonstationary time series. Subsequent
methodological work has emphasized its usefulness for distinguishing
long-range temporal dependence from local trends
\citep{hardstone2012dfa}. Building on DFA,
\citet{podobnik2008dcca} introduced DCCA to identify power-law cross-correlations between two simultaneously
observed nonstationary series. \citet{zebende2011dcca} subsequently proposed
the DCCA cross-correlation coefficient,
$\rho_{\mathrm{DCCA}}$, which provides a bounded and scale-dependent measure
of the strength and direction of detrended cross-correlation. These methods
are therefore well suited to sequential sporting processes where dependence
may operate across different temporal scales.

An important development in the DCCA literature is the recognition that
cross-correlation need not remain constant throughout a series. For example,
\citet{marinho2013dcca} examine local correlation using DCCA-based measures.
More explicitly, \citet{guedes2019sliding} introduce a sliding-window
implementation of $\rho_{\mathrm{DCCA}}$ that measures cross-correlation as
a function of both time and scale. The idea has subsequently been extended
to multiple nonstationary series using a detrended multiple
cross-correlation coefficient with sliding windows
\citep{guedes2021multiple}. Thus, the existing methodological literature
already allows cross-correlation structures to evolve locally over time.

The present study builds on this literature but adopts a different basis. Rather than defining local dependence solely through a
mechanically moving chronological window, we condition DCCA estimation on cricket relevant match states. Two temporally adjacent segments of
a run chase may represent very different competitive environments if their
required run rates or remaining batting resources differ substantially.
Conversely, observations from different matches may represent comparable
states when the same combinations of scoreboard demand and resources are
present. Defining the blocks in terms of match conditions therefore allows the analysis to reflect the actual situation of the chase.

Motivated by this, we develop a DCCA-based framework for
examining pressure performance dependence in Indian Premier League (IPL)
run chases. RRR is used as an observable measure of scoreboard
pressure, while runs scored and wicket occurrence represent two distinct
dimensions of batting response. We first employ DFA to characterize
temporal persistence in franchise level ball-by-ball scoring and then use
DCCA to quantify the scale-dependent relationship between RRR and batting
outcomes. This provides an initial aggregate characterization of pressure performance dependence across franchises.

The analysis is subsequently extended by estimating DCCA coefficients
within consecutive blocks characterized by the prevailing match state.
These states incorporate innings phase, RRR, and wickets remaining, thereby
conditioning the dependence calculation jointly on scoreboard pressure and
available batting resources. The resulting local DCCA coefficients are then
treated as quantities of interest in their own right. Linear and interaction
models are used to examine whether the pressure--wicket dependence varies
systematically with match conditions, while bootstrap and spline methods
are used to assess stability and nonlinearity. Finally, segmented regression
is employed to investigate whether the relationship exhibits a possible
change in slope. This final step is conceptually related to the wider
structural change literature, in which unknown changes in regression
relationships are identified from the data \citep{baiperron1998}.

The empirical results indicate that the pressure--wicket dependence
structure is not static. In particular, the initial negative DCCA
association between RRR and wicket occurrence tends to weaken
as RRR increases, and the RRR effect remains comparatively stable under
bootstrap resampling. Nonlinear specifications further suggest that
the relationship may flatten under very high RRRs. A segmented specification identifies a candidate transition near an RRR of
$20.31$. However, substantial uncertainty surrounding this estimate means
that it should not be interpreted as a universal threshold. The stronger empirical conclusion is that the cross-correlation structure itself changes with the state and severity of the chase.

The contribution of this study is threefold. First, we provide a multiscale
characterization of scoreboard pressure and batting outcomes in T20 cricket
using DFA and DCCA. Second, while previous cricket research has constructed
scalar pressure indices based on RRR and remaining resources
\citep{mallawaarachchi2024pressure}, and previous DCCA research has allowed
cross-correlation to vary through moving windows
\citep{guedes2019sliding}, we combine these two perspectives by estimating
dependence within cricket-specific states defined by scoreboard pressure,
innings phase, and batting resources. Third, we model the resulting local
DCCA coefficients to investigate whether the dependence structure itself
changes systematically as scoreboard pressure increases. The analysis
therefore shifts attention from measuring the level of pressure to
characterizing the evolving statistical relationship between pressure and
performance.

Importantly, RRR is interpreted throughout as scoreboard pressure
rather than as a direct measure of psychological pressure. The broader
literature documents choking and other behavioral responses to high stakes
situations
\citep{dohmen2008professionals,ariely2009large,cao2011pressure,mesagno2017choking,dasilva2024cognitive}, but the present analysis identifies
statistical dependence in observed match outcomes and does not establish the
psychological mechanism producing that dependence.

The remainder of the paper is organized as follows.
Section~\ref{sec:data_dfa} describes the IPL data and construction of the
ball-by-ball variables with a preliminary DFA analysis. Section~\ref{sec:dcca} presents the DCCA
methodology and the initial franchise-level analysis.
Section~\ref{sec:state_dcca} develops the match-state-controlled DCCA
framework. Section~\ref{sec:nonlinear} investigates nonlinearities and
potential threshold behavior. Section~\ref{sec:discussion} discusses the
main findings, followed by the limitations and future directions (Section~\ref{sec:limitations}), and the
concluding remarks (Section~\ref{sec:conclusion}).

\section{Data and preliminary DFA analysis}
\label{sec:data_dfa}
This section describes the construction of the ball-by-ball time series used in the empirical analysis and provides a preliminary examination of temporal persistence in team scoring patterns using DFA. The purpose of the DFA analysis is to establish whether the scoring sequences exhibit non-random temporal dependence before examining their relationship with dynamically evolving scoreboard pressure through DCCA.

\subsection{Data and sample construction}
\label{subsec:data}

The empirical analysis uses historical ball-by-ball data from the IPL, covering matches played between April 2008 and May
2024. The dataset is publicly available through Kaggle and be accessed at \citet{iplkaggle}. The data consist of two complementary files. The match-level dataset
contains information on 1,095 IPL matches, including the season, match date,
participating teams, match winner, target score, and target overs. The
delivery-level dataset contains $2,60,920$ ball-by-ball observations and records,
among other variables such as the batting and bowling teams, innings number, over
and ball number, runs scored, extras, and wicket occurrences. 

The two datasets are linked through a unique match identifier. Within each
match and innings, deliveries are retained in their observed order, while
match dates are used to arrange matches chronologically across IPL seasons.
This preserves the temporal ordering required for the subsequent fluctuation
and cross-correlation analyses.

Several IPL franchises underwent name changes during the sample period.
To maintain a consistent franchise-level interpretation, historical names
corresponding to the same franchise were harmonized prior to the analysis.
Specifically, Delhi Daredevils and Delhi Capitals were treated as Delhi
Capitals; Kings XI Punjab and Punjab Kings as Punjab Kings; Royal Challengers
Bangalore and Royal Challengers Bengaluru as Royal Challengers Bangalore;
and Rising Pune Supergiants and Rising Pune Supergiant as Rising Pune
Supergiant. Franchises representing distinct organizations, such as Deccan
Chargers and Sunrisers Hyderabad, were retained separately. Following this
harmonization, the sample contains 15 distinct IPL franchises.

For franchise $i$, define $X_{i,t},\,\ t=1,\ldots,N_i$
as the total number of runs recorded on the $t^{th}$
chronological delivery faced by franchise $i$, and $N_i$ denotes the total
number of deliveries available for that franchise. Hence $\{X_{i,1},X_{i,2},\ldots,X_{i,N_i}\}$
represents the chronological ball-by-ball scoring history of franchise $i$
over the sample period.

For the subsequent analysis of scoreboard pressure, attention is placed on
second-innings run chases. Let $T_m$ denote the target in match $m$,
$C_{m,t}$ the cumulative score immediately prior to delivery $t$, and
$B_{m,t}$ the number of legal deliveries remaining immediately before that delivery. The number of runs
required is
\begin{equation*}
D_{m,t}=T_m-C_{m,t},
\end{equation*}
and the corresponding RRR is
\begin{equation}
RRR_{m,t}
=
\frac{6D_{m,t}}{B_{m,t}},
\quad B_{m,t}>0.
\label{eq:rrr}
\end{equation}

The Current Run Rate (CRR) at the same point is obtained from the runs
already scored and the number of legal deliveries completed. Together, CRR
and RRR provide a simple representation of the evolving relationship between
the batting team's realized scoring rate and the rate required to successfully
complete the chase.

\begin{figure}[H]
    \centering
    \includegraphics[width=0.60\textwidth]{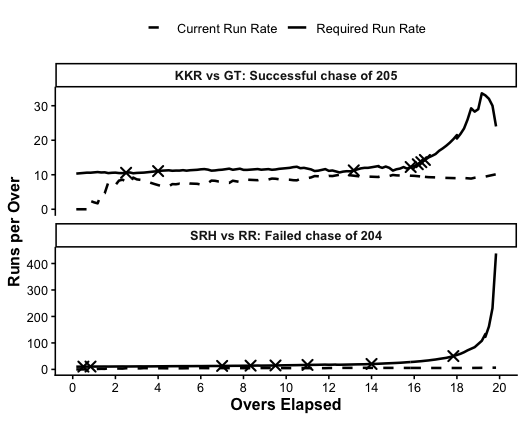}
    \caption{Evolution of CRR and RRRs in two representative
    IPL run chases with similar targets but contrasting outcomes. The curves
    show how realized scoring performance and scoreboard pressure evolve
    through the innings, while crosses denote wicket events.}
    \label{fig:plot1}
\end{figure}

Figure~\ref{fig:plot1} illustrates this behaviour using two representative IPL
run chases with very similar targets but contrasting outcomes. The figure
tracks the evolution of the CRRs and RRRs through the innings,
while wicket events are marked as stars. The comparison demonstrates how
scoreboard pressure can evolve substantially within a chase even when the
initial target is similar. It also motivates treating RRR as a dynamically
changing match-state variable rather than as a fixed characteristic of an
inning.

\subsection{The DFA}
\label{subsec:dfa}

Before examining the relationship between scoring behavior and dynamically
changing scoreboard pressure, we first investigate whether franchise level ball-by-ball scoring sequences themselves exhibit temporal persistence.
DFA is used for this purpose because it
characterizes scaling behavior while removing local trends from potentially
nonstationary time series.

For a scoring sequence $\{X_t\}_{t=1}^{N}$, let
\begin{equation*}
\bar{X}
=
\frac{1}{N}\sum_{t=1}^{N}X_t
\end{equation*}
denote its sample mean. The corresponding integrated profile is constructed
as
\begin{equation}
Y(k)
=
\sum_{t=1}^{k}(X_t-\bar{X}),
\quad k=1,\ldots,N.
\label{eq:dfa_profile}
\end{equation}

The integrated profile is divided into non-overlapping windows of length
$n$. Logarithmically spaced window sizes ranging from 10 deliveries to
approximately $N/10$ are considered. Within each window $\nu$, a linear
trend $\widehat{Y}_{\nu}(k)$ is fitted and subsequently removed.

The detrended variance within the $\nu^{th}$ window is
\begin{equation*}
F_{\nu}^{2}(n)
=
\frac{1}{n}
\sum_{k=1}^{n}
\left[
Y_{\nu}(k)-\widehat{Y}_{\nu}(k)
\right]^2.
\end{equation*}
Averaging across the $N_n$ available windows gives the fluctuation function
\begin{equation}
F(n)
=
\left[
\frac{1}{N_n}
\sum_{\nu=1}^{N_n}
F_{\nu}^{2}(n)
\right]^{1/2},
\label{eq:dfa_fluctuation}
\end{equation}
where $N_n$ denotes the number of windows of length $n$.

For a process exhibiting scaling behavior, the fluctuation function follows
\begin{equation}
F(n)\propto n^H,
\label{eq:dfa_scaling}
\end{equation}
or, equivalently
\begin{equation*}
\log F(n)=c+H\log n,
\end{equation*}
where $H$ denotes the DFA scaling exponent, which is estimated as the slope of the
linear relationship between $\log F(n)$ and $\log n$. Conventionally
\begin{equation}
\begin{cases}
H<0.5, & \text{anti-persistent behavior},\\
H\approx0.5, & \text{approximately uncorrelated behavior},\\
H>0.5, & \text{persistent behavior}.
\end{cases}
\label{eq:dfa_interpretation}
\end{equation}

Thus, an estimated value above $0.5$ provides evidence that ball-by-ball
scoring fluctuations possess temporal persistence over the scales under
consideration.

\subsection{Preliminary evidence of persistence}
\label{subsec:dfa_results}

DFA was applied separately to the chronological scoring sequence of each
of the 15 harmonized IPL franchises. Table~\ref{tab:dfa_results} presents
the resulting scaling exponents together with the corresponding number of
deliveries.

The estimated scaling exponent exceeds $0.5$ for every franchise, with
values ranging from $0.5291$ for Kochi Tuskers Kerala to $0.6055$ for
Royal Challengers Bangalore. Thus, evidence of persistence is observed
throughout the IPL sample rather than being restricted to a small number
of long-established franchises. At the same time, the estimated exponents
are generally relatively close to $0.5$, suggesting that the observed
persistence is mild rather than particularly strong.

\begin{figure}[H]
    \centering
    \includegraphics[width=0.6\textwidth]{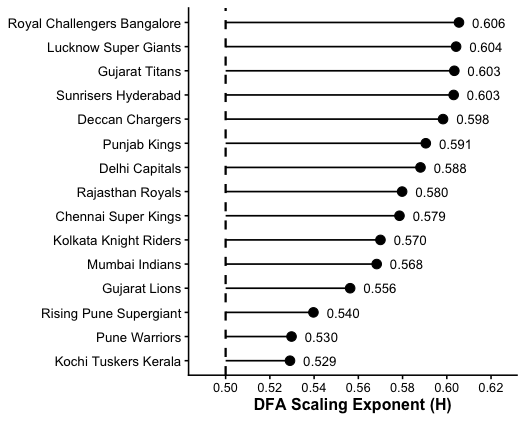}
    \caption{Estimated DFA scaling exponents across IPL franchises. The
    dashed vertical line at $H=0.5$ denotes the benchmark for an
    approximately uncorrelated process. All estimated exponents exceed
    $0.5$, indicating mild persistence in franchise-level ball-by-ball
    scoring sequences.}
    \label{fig:plot2}
\end{figure}

Figure~\ref{fig:plot2} provides a graphical comparison of the estimated
scaling exponents for all franchises. The dashed vertical line at
$H=0.5$ represents the benchmark associated with an approximately
uncorrelated process. All estimated values lie to the right of this
benchmark. The visualization also highlights cross-franchise heterogeneity:
Royal Challengers Bangalore, Lucknow Super Giants, Gujarat Titans, and
Sunrisers Hyderabad exhibit comparatively larger estimated scaling
exponents, whereas Kochi Tuskers Kerala, Pune Warriors, and Rising Pune
Supergiant lie considerably closer to the uncorrelated benchmark. The latter
estimates should be interpreted with additional caution because these
short-lived franchises contribute substantially fewer observations.

\paragraph{\textbf{Robustness to innings boundaries:}}
The franchise-level DFA construction combines chronologically ordered
deliveries across matches in order to obtain sufficiently long series for
estimating scaling behavior. Such concatenation may create artificial
adjacency between the final delivery faced by a franchise in one inning
and the first delivery faced in its subsequent innings. To assess whether
the observed persistence is driven by these artificial boundaries, DFA was
recomputed using only fluctuation windows contained entirely within
individual innings.

Using window sizes up to 60 deliveries, the resulting DFA exponents for the
four longest-running franchises were $0.5609$ for Mumbai Indians, $0.5490$
for Kolkata Knight Riders, $0.5532$ for Chennai Super Kings, and $0.5621$
for Royal Challengers Bangalore. Although somewhat smaller than the
corresponding estimates from the fully concatenated series, each remains
above $0.5$. As an additional benchmark, randomly permuting the ball-by-ball
scoring sequences resulted in DFA exponents close to $0.5$. These checks
suggest that the observed persistence is not solely an artifact of
concatenating scoring sequences across innings.

\begin{figure}[H]
    \centering
    \includegraphics[width=0.6\textwidth]{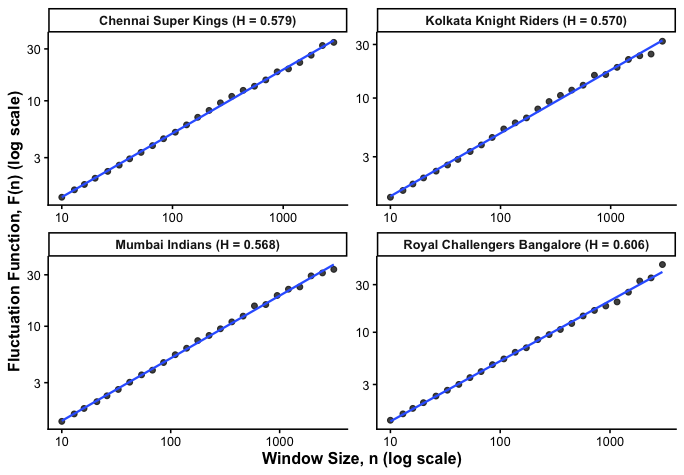}
    \caption{Log--log relationship between the DFA fluctuation function
    $F(n)$ and window size $n$ for Mumbai Indians, Kolkata Knight Riders,
    Chennai Super Kings, and Royal Challengers Bangalore. The fitted
    slopes correspond to the estimated DFA scaling exponents $H$.}
    \label{fig:plot3}
\end{figure}

Figure~\ref{fig:plot3} provides a closer view of the scaling relationships
for the four franchises with the longest histories. The fluctuation function
is plotted against window size on logarithmic scales, together with the
corresponding fitted linear relationships. The approximately linear
log--log patterns provide visual support for the power-law representation
in \eqref{eq:dfa_scaling}. The slopes are consistently positive
and correspond to the estimated DFA exponents reported above. Importantly,
the similarity in the overall scaling pattern across franchises suggests
that the evidence of persistence is not being driven by a single team.

Taken together, Table~\ref{tab:dfa_results} and
Figures~\ref{fig:plot2}--\ref{fig:plot3} provide evidence of mild but
systematic temporal persistence in IPL ball-by-ball scoring sequences.
The purpose of this preliminary analysis is not to rank franchises according
to persistence, but to establish that the scoring process contains temporal
structure warranting further investigation.

DFA is a univariate procedure, which quantifies the dependence
structure within the scoring process itself but does not reveal whether this
structure is related to changes in the prevailing match environment.
Figure~\ref{fig:plot1}, illustrates that the constraints faced
by a chasing team evolve continually throughout an innings. This motivates
the transition to DCCA, through
which the next section examines the relationship between ball-by-ball
performance and dynamically changing scoreboard pressure.

\section{The DCCA}
\label{sec:dcca}

The DFA results in Section~\ref{sec:data_dfa} provide evidence of mild
temporal persistence in franchise-level ball-by-ball scoring sequences.
As stated before, DFA is inherently univariate and therefore cannot determine
whether fluctuations in scoring behavior are systematically associated
with the evolving constraints of a run chase. To examine this relationship,
we use DCCA, which quantifies
cross-dependence between two potentially nonstationary series after removing
local trends.

\subsection{Construction of the pressure--performance series}
\label{subsec:dcca_data}

The DCCA analysis focuses on second-innings run chases, for which the target
score is known. For each delivery $t$ in match $m$, the prevailing match
state is represented by $C_{m,t}, B_{m,t}, D_{m,t}, RRR_{m,t}$ as defined in Section 2.1. Because these variables are constructed immediately prior to delivery $t$, the measure of scoreboard pressure does not incorporate information generated
by the current delivery itself.

Wide deliveries and no-balls are excluded when counting legal deliveries,
while their contribution to the score is retained where appropriate.

For each delivery, let $R_{m,t}$ denote the total number of runs scored on
that delivery. Wicket occurrence is represented by the binary variable
\begin{equation}
W_{m,t}
=
\begin{cases}
1, & \text{if a wicket is recorded on delivery }t,\\
0, & \text{otherwise}.
\end{cases}
\label{eq:wicket_indicator}
\end{equation}

The empirical analysis therefore considers two pressure--performance
systems, $(RRR_{m,t},R_{m,t})$ and
$(RRR_{m,t},W_{m,t}).$ The first captures the relationship between scoreboard pressure and realized
scoring, while the second captures the relationship between scoreboard
pressure and wicket occurrence.

\subsection{DCCA methodology}
\label{subsec:dcca_method}

Consider two time series of equal lengths, $\{x_t\}_{t=1}^{N}
\,\ \text{and} \,\
\{y_t\}_{t=1}^{N}.$ Let $\bar{x}$ and $\bar{y}$ denote their respective sample means. The
corresponding integrated profiles are
\begin{equation}
X(k)
=
\sum_{t=1}^{k}(x_t-\bar{x}),
\qquad k=1,\ldots,N,
\label{eq:dcca_profile_x}
\end{equation}
and
\begin{equation}
Y(k)
=
\sum_{t=1}^{k}(y_t-\bar{y}),
\qquad k=1,\ldots,N.
\label{eq:dcca_profile_y}
\end{equation}

For a selected scale $n$, the integrated profiles are divided into windows
of length $n$. Within each window $\nu$, first-order polynomial trends are
fitted separately to the two integrated profiles. Denote these local trends
by $\widehat{X}_{\nu}(k)$ and $\widehat{Y}_{\nu}(k)$.

The detrended covariance within the $\nu^{th}$ window is
\begin{equation}
f_{DCCA}^{2}(\nu,n)
=
\frac{1}{n}
\sum_{k=1}^{n}
\left[
X_{\nu}(k)-\widehat{X}_{\nu}(k)
\right]
\left[
Y_{\nu}(k)-\widehat{Y}_{\nu}(k)
\right].
\label{eq:dcca_local_cov}
\end{equation}
Averaging across the $N_n$ available windows gives
\begin{equation}
F_{DCCA}^{2}(n)
=
\frac{1}{N_n}
\sum_{\nu=1}^{N_n}
f_{DCCA}^{2}(\nu,n).
\label{eq:dcca_cov}
\end{equation}
The corresponding detrended variances of the two series are
\begin{equation}
F_{DFA,x}^{2}(n)
=
\frac{1}{N_n}
\sum_{\nu=1}^{N_n}
\frac{1}{n}
\sum_{k=1}^{n}
\left[
X_{\nu}(k)-\widehat{X}_{\nu}(k)
\right]^2,
\label{eq:dcca_var_x}
\end{equation}
and
\begin{equation}
F_{DFA,y}^{2}(n)
=
\frac{1}{N_n}
\sum_{\nu=1}^{N_n}
\frac{1}{n}
\sum_{k=1}^{n}
\left[
Y_{\nu}(k)-\widehat{Y}_{\nu}(k)
\right]^2.
\label{eq:dcca_var_y}
\end{equation}
This procedure removes local trends before evaluating covariance, thereby
allowing cross-dependence to be examined without attributing common local
trends directly to cross-correlation.

\subsection{The DCCA cross-correlation coefficient}
\label{subsec:rho_dcca}

The magnitude and direction of detrended cross-correlation at scale $n$
are quantified using the DCCA cross-correlation coefficient
\begin{equation}
\rho_{\mathrm{DCCA}}(n)
=
\frac{
F_{DCCA}^{2}(n)
}{
F_{DFA,x}(n)F_{DFA,y}(n)
}.
\label{eq:rho_dcca}
\end{equation}
The coefficient satisfies
\begin{equation*}
-1
\leq
\rho_{\mathrm{DCCA}}(n)
\leq
1.
\end{equation*}
Accordingly,
\begin{equation*}
\begin{cases}
\rho_{\mathrm{DCCA}}(n)>0,
& \text{positive detrended cross-correlation},\\
\rho_{\mathrm{DCCA}}(n)\approx0,
& \text{weak or absent detrended cross-correlation},\\
\rho_{\mathrm{DCCA}}(n)<0,
& \text{negative detrended cross-correlation}.
\end{cases}
\end{equation*}
It is important to distinguish this coefficient from the DCCA scaling
exponent. If the detrended cross-covariance exhibits power-law scaling,
\begin{equation*}
F_{DCCA}(n)\propto n^{\lambda},
\end{equation*}
then $\lambda$ characterizes the scaling behavior of the cross-covariance.
It does not directly measure the magnitude or direction of the
cross-correlation. Since the objective of the present study is to quantify
the direction and strength of the relationship between scoreboard pressure
and batting outcomes, the analysis focuses on
$\rho_{\mathrm{DCCA}}(n)$.

\subsection{Choice of DCCA scale}
\label{subsec:dcca_scale}

Since $\rho_{\mathrm{DCCA}}(n)$ is scale dependent, the scale must be
specified before interpreting the pressure--performance relationship. In
the primary analysis, we set $n=30$ corresponding to approximately five overs of legal deliveries. This provides
a natural medium-horizon representation of a T20 run chase: the window is
sufficiently long to capture sustained changes in scoring behavior while
remaining short enough to reflect evolving within-innings scoreboard
conditions.

For franchise $i$, we therefore define
\begin{equation}
\rho_{\mathrm{runs},i}(30)
=
\rho_{\mathrm{DCCA},i}
(RRR,Runs;n=30),
\label{eq:rho_runs_30}
\end{equation}
and
\begin{equation}
\rho_{\mathrm{wickets},i}(30)
=
\rho_{\mathrm{DCCA},i}
(RRR,Wickets;n=30).
\label{eq:rho_wickets_30}
\end{equation}

The first coefficient measures the detrended association between scoreboard
pressure and realized scoring over approximately a five-over horizon. A
positive value indicates that higher RRR tends to coincide locally with
higher scoring after detrending, whereas a negative value indicates an
inverse association.

The second coefficient measures the corresponding association between
scoreboard pressure and wicket occurrence. Both coefficients are interpreted
as measures of statistical dependence and not as evidence of a causal
response to changes in RRR.

\subsection{An exploratory composure index}
\label{subsec:composure}

To summarize the two dimensions of pressure response, the initial analysis
combines the scoring and wicket coefficients through an exploratory
Composure Index
\begin{equation}
C_i(30)
=
\rho_{\mathrm{runs},i}(30)
-
\rho_{\mathrm{wickets},i}(30).
\label{eq:composure30}
\end{equation}
The construction treats the run-scoring component as the favorable
dimension and the wicket component as an offsetting dimension. A relatively
larger value of $C_i(30)$ therefore represents a more favorable joint
pressure--performance profile, while a smaller value represents a less
favorable profile.

The index is deliberately interpreted in a comparative rather than
psychological sense. In particular, terms such as ``composure'' are used
as convenient labels for the statistical construction and should not be
interpreted as direct measurements of player psychology.

\subsection{Initial franchise-level results}
\label{subsec:dcca_results}

The initial franchise-level DCCA analysis was conducted for Chennai Super
Kings, Royal Challengers Bangalore, Kolkata Knight Riders,
and Mumbai Indians. For each franchise, the DCCA procedure was applied
separately to the RRR--runs and RRR--wickets pairs. The resulting
coefficients were then combined according to \eqref{eq:composure30}
to obtain the exploratory Composure Index, $C_i(30)$. Table~\ref{tab:composure_initial} reports the resulting index values for
the four franchises.

All four franchises exhibit negative values of the exploratory index,
although substantial cross-franchise heterogeneity is evident. Chennai
Super Kings record the value closest to zero ($-0.046$), followed by Royal
Challengers Bangalore ($-0.217$), Kolkata Knight Riders ($-0.222$), and
Mumbai Indians ($-0.273$). Thus, within this initial comparison, Chennai
Super Kings
exhibits the largest value of the joint pressure--performance measure,
whereas Mumbai Indians exhibits the smallest.

\begin{figure}[H]
    \centering
    \includegraphics[width=0.6\textwidth]{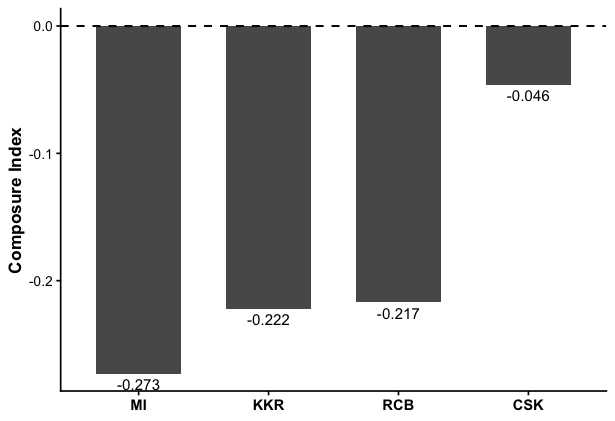}
    \caption{Exploratory franchise-level DCCA Composure Index at scale
    $n=30$ deliveries. Values closer to zero represent a relatively larger
    joint pressure--performance measure. The index is used as a comparative
    statistical summary and is not interpreted as a direct psychological
    measure of composure.}
    \label{fig:composure}
\end{figure}

Figure~\ref{fig:composure} provides a graphical representation of these
differences. The separation of Chennai
Super Kings from the remaining franchises is
particularly noticeable, whereas Royal Challengers Bangalore and Kolkata Knight Riders have very similar index
values. Mumbai Indians records the most negative value among the four. The graphical
comparison therefore reinforces the heterogeneity observed in
Table~\ref{tab:composure_initial}.

The observed differences provide preliminary evidence that the joint
association between scoreboard pressure, scoring, and wicket occurrence
may vary across franchises. These estimates should, however, not be
interpreted as fixed or intrinsic characteristics of the teams. Each
franchise-level coefficient aggregates deliveries observed under widely
different match conditions, including different stages of the innings,
RRRs, and levels of remaining batting resources.

Moreover, the construction of $C_i(30)$ assigns an equal contribution to
the scoring and wicket components. This assumption is restrictive because
the consequence of a wicket need not remain constant throughout a run
chase. For example, a wicket lost early in an inning with substantial
batting resources remaining may have a very different implication from a
wicket lost late in the innings under a high RRR.

The initial DCCA results should therefore be viewed as an exploratory
benchmark. They establish that the pressure--performance relationship
exhibits meaningful cross-franchise variation, while simultaneously
highlighting the limitations of representing this relationship through a
single static franchise-level quantity. These limitations motivate the
state-dependent analysis developed in the subsequent section.

\subsection{Limitations of the aggregate DCCA measure}
\label{subsec:dcca_limitations}

Although the franchise-level index provides a convenient exploratory
summary, it imposes two restrictive assumptions. First,
\eqref{eq:composure30} assigns an equal and constant contribution
to the scoring and wicket components. There is no a priori reason why a
unit change in the wicket-related DCCA coefficient should offset a unit
change in the run-related coefficient.

Second, the aggregate analysis assumes that the
pressure--performance relationship can be summarized meaningfully across
heterogeneous match situations. The consequence of losing a wicket is
unlikely to remain constant throughout a T20 chase. A wicket lost early in
an inning with substantial batting resources remaining may have a very
different implication from a wicket lost during the death overs when the
RRR is high and few wickets remain.

More generally, the relationship between scoreboard pressure and batting
outcomes may depend jointly on the current RRR, the phase of
the innings, and the number of wickets remaining. Aggregating across these
states can conceal such heterogeneity and potentially produce a
franchise-level coefficient that does not accurately characterize any
specific match situation.

The franchise-level DCCA analysis is therefore treated as an exploratory
starting point rather than the final characterization of pressure response.
The subsequent analysis relaxes the assumption of a static aggregate
relationship and investigates whether the DCCA structure changes
systematically with the prevailing state of the run chase.

\section{State-dependent DCCA framework}
\label{sec:state_dcca}

The aggregate analysis in Section~\ref{sec:dcca} provides evidence that the
relationship between scoreboard pressure and batting outcomes differs across
franchises. However, the construction of the Composure Index in \eqref{eq:composure30} implicitly treats the contribution of wicket
loss as constant across all match situations. This is a restrictive
assumption in a T20 run chase, where the consequence of losing a wicket may
depend strongly on the prevailing RRR, the stage of the
innings, and the batting resources remaining.

This section therefore develops a state-dependent extension of the DCCA
framework. Rather than treating the pressure--performance relationship as
a fixed franchise characteristic, the proposed approach estimates it within
locally homogeneous match states. This allows the association between
scoreboard pressure and wicket occurrence to vary with the evolving geometry
of the run chase.

\subsection{From a static to a weighted composure measure}
\label{subsec:alpha}

A natural generalization of the exploratory index in
\eqref{eq:composure30} is obtained by introducing a wicket-penalty
parameter $\alpha$. For franchise $i$, define
\begin{equation}
C_i(\alpha)
=
\rho_{\mathrm{runs},i}
-
\alpha\,\rho_{\mathrm{wickets},i},
\label{eq:weighted_composure}
\end{equation}
where $\alpha>0$ represents the relative importance assigned to the
wicket-related component. The original index corresponds to the special
case $\alpha=1$.

\eqref{eq:weighted_composure} makes an explicit assumption which was absent in the original construction. In particular, fixing $\alpha=1$
assumes that the run-scoring and wicket components enter the index with equal
magnitude. More generally, allowing $\alpha$ to vary provides a mechanism
through which the relative cost of wicket loss can be estimated rather than
imposed.

An initial attempt was therefore made to estimate a common value
$\alpha^{*}$ using franchise-level match outcomes. The objective was to
identify a value of $\alpha$ for which the resulting composure measure was
most informative about successful run chases. However, the estimated
parameter proved highly unstable. Bootstrap estimation produced substantial
dispersion, while relatively small perturbations in $\alpha$ resulted in
large changes in the franchise rankings.

This instability is informative rather than merely computational. It
suggests that there may be no single wicket-penalty parameter capable of
summarizing the role of wickets across all run-chase situations. In
particular, aggregating deliveries across heterogeneous match states can
obscure the conditional nature of the relationship between pressure,
scoring, and wicket loss. This motivates replacing the static parameter
$\alpha$ with a state-dependent representation.

\subsection{Definition of match state}
\label{subsec:match_state}

Let the match state immediately prior to delivery $t$ in match $m$ be
represented by
\begin{equation}
S_{m,t}
=
\left(
P_{m,t},
RRR_{m,t},
W^{R}_{m,t}
\right),
\label{eq:state_vector}
\end{equation}
where $P_{m,t}$ denotes the phase of the innings, $RRR_{m,t}$ is the
RRR defined in \eqref{eq:rrr}, and
$W^{R}_{m,t}$ denotes the number of wickets remaining.

The innings phase is defined as
\begin{equation}
P_{m,t}
=
\begin{cases}
\text{Early}, & 1\leq \text{over}\leq 6,\\
\text{Middle}, & 7\leq \text{over}\leq 15,\\
\text{Death}, & 16\leq \text{over}\leq 20.
\end{cases}
\label{eq:innings_phase}
\end{equation}

Thus, two deliveries are regarded as belonging to comparable match states
when they occur under similar combinations of innings phase, RRR, and remaining batting resources.

This representation separates chronological match time from the underlying
constraints of the chase. For example, two observations occurring in the
same over need not represent comparable pressure states if their RRRs or available wickets differ substantially. Conversely, deliveries
from different matches may represent similar states when the corresponding
values of $RRR$ and wickets remaining are comparable.

\subsection{State-controlled DCCA}
\label{subsec:state_controlled_dcca}

To estimate the local dependence structure, the second-innings data are
partitioned into consecutive blocks corresponding to relatively similar
match states. Only blocks containing at least 12 deliveries are retained,
thereby ensuring a minimum amount of information for local detrending and
cross-correlation estimation.

Let $\mathcal{B}_j$ denote the $j$th admissible block and let
\begin{equation*}
n_j = |\mathcal{B}_j|
\end{equation*}
denote its length. For each block, the DCCA procedure described in
Section~\ref{subsec:dcca_method} is applied to the locally observed series.

The state-specific scoring coefficient is
\begin{equation}
\rho_{\mathrm{runs},j}
=
\rho_{\mathrm{DCCA}}
\left(
RRR,Runs \mid \mathcal{B}_j
\right),
\label{eq:state_runs}
\end{equation}
while the corresponding wicket coefficient is
\begin{equation}
\rho_{\mathrm{wickets},j}
=
\rho_{\mathrm{DCCA}}
\left(
RRR,Wickets \mid \mathcal{B}_j
\right).
\label{eq:state_wickets}
\end{equation}
Each local estimate is therefore associated with a state vector
\begin{equation}
Z_j
=
\left(
\overline{RRR}_j,
\overline{W}^{R}_j,
P_j
\right),
\label{eq:block_state}
\end{equation}
where $\overline{RRR}_j$ denotes the mean RRR within the
block, $\overline{W}^{R}_j$ denotes the mean number of wickets remaining,
and $P_j$ denotes the corresponding innings phase.

The key distinction from the aggregate analysis is therefore
\begin{equation}
\rho_{\mathrm{wickets}}
\quad\longrightarrow\quad
\rho_{\mathrm{wickets}}(S).
\label{eq:state_transition}
\end{equation}
Rather than interpreting the DCCA wicket coefficient as a fixed
franchise-level quantity, it is now treated as a function of the prevailing
match state.

\subsection{Modeling the state-dependent wicket relationship}
\label{subsec:state_regression}

The resulting block-level estimates allow the variation in the wicket
coefficient to be modeled statistically. As an initial specification,
consider
\begin{equation}
\rho_{\mathrm{wickets},j}
=
\beta_0
+
\beta_1\overline{RRR}_j
+
\beta_2\overline{W}^{R}_j
+
\beta_3 I(P_j=\text{Early})
+
\beta_4 I(P_j=\text{Death})
+
\varepsilon_j,
\label{eq:state_base_model}
\end{equation}
where the middle phase serves as the reference category. This model tests whether variation in the local pressure--wicket
relationship is explained by scoreboard pressure, remaining batting
resources, and innings phase.

To allow the influence of RRR to depend on the available
batting resources, an interaction specification is also considered, which is given as
\begin{align}
\rho_{\mathrm{wickets},j}
={}&
\beta_0
+
\beta_1\overline{RRR}_j
+
\beta_2\overline{W}^{R}_j
+
\beta_3 I(P_j=\text{Early})
+
\beta_4 I(P_j=\text{Death}) \nonumber\\
&+
\beta_5
\left(
\overline{RRR}_j
\times
\overline{W}^{R}_j
\right)
+
\varepsilon_j.
\label{eq:state_interaction_model}
\end{align}
The interaction term allows the association between increasing scoreboard
pressure and the wicket-related DCCA coefficient to differ according to
the amount of batting resources still available.

\subsection{Linear state-dependent results}
\label{subsec:state_results}

Table~\ref{tab:state_base} reports the estimates from the baseline
state-dependent regression. The most prominent result is the positive and highly significant coefficient
on mean RRR ($\widehat{\beta}_1=0.0054$, $p<0.001$). Since the baseline
DCCA wicket coefficient is negative, the positive RRR coefficient implies
that this negative relationship moves toward zero as the RRR
increases. Mean wickets remaining also enters positively and significantly
($\widehat{\beta}_2=0.0108$, $p=0.001$).

In contrast, once RRR and remaining wickets are controlled
for, the early and death-phase indicators are statistically insignificant.
This suggests that the observed variation in the pressure--wicket
relationship is more closely associated with the simultaneous scoreboard
state than with the over number alone.

Table~\ref{tab:state_interaction} reports the corresponding interaction
model. After inclusion of the interaction term, mean RRR remains positive and
statistically significant ($\widehat{\beta}_1=0.0034$, $p=0.024$).
The estimated interaction coefficient is positive but does not attain
conventional statistical significance ($p=0.116$). Consequently, the
data provide stronger evidence for a direct association between scoreboard
pressure and the local DCCA wicket coefficient than for an interaction
between pressure and remaining wickets.

Taken together, these results reject a simple interpretation of the wicket
component as a constant franchise-level penalty. Instead,
$\rho_{\mathrm{wickets}}$ varies systematically with the prevailing match
state, particularly with RRR. At the same time, the linear
specifications impose a constant marginal effect of RRR. The observed
state dependence need not be linear, and the response may change more
sharply once scoreboard pressure becomes sufficiently severe. This
possibility motivates the nonlinear and threshold analysis considered in
the next section.

\section{Nonlinear and threshold analysis}
\label{sec:nonlinear}

The linear state-dependent models in Section~\ref{sec:state_dcca} indicate
that the local DCCA wicket coefficient becomes less negative as RRR increases. However, the assumption of a constant marginal effect
may be restrictive. In particular, the relationship between scoreboard
pressure and wicket-related dependence may change more rapidly at some
levels of RRR than at others. We therefore examine nonlinear specifications,
bootstrap uncertainty, and a possible structural breakpoint.

\subsection{Spline-based nonlinear model}
\label{subsec:spline}

To allow the relationship between RRR and the DCCA wicket
coefficient to vary flexibly, we replace the linear RRR term with a
B-spline representation. The model is written as
\begin{equation}
\rho_{\mathrm{wickets},j}
=
\beta_0
+
\sum_{k=1}^{4}\gamma_k B_k
\left(
\overline{RRR}_j
\right)
+
\beta_W \overline{W}^{R}_j
+
\varepsilon_j,
\label{eq:spline_model}
\end{equation}
where $B_k(\cdot)$ denotes the $k^{th}$ basis function of a four-degree-of-freedom
B-spline, $\overline{RRR}_j$ is the mean RRR within block $j$,
and $\overline{W}^{R}_j$ denotes mean wickets remaining. Table~\ref{tab:spline_results} reports the corresponding coefficient
estimates.

The estimated spline terms indicate that the relationship between RRR and
$\rho_{\mathrm{wickets}}$ is not well represented by a simple monotonic
linear trend. In particular, the fitted curve becomes more negative at low
to moderate levels of RRR before subsequently increasing toward zero as
scoreboard pressure becomes more severe. Mean wickets remaining continues
to enter positively and significantly, consistent with the state-dependent
results reported previously.

\begin{figure}[H]
    \centering
    \includegraphics[width=0.60\textwidth]{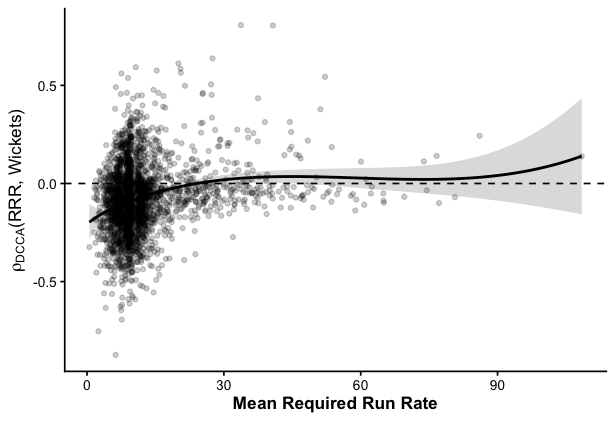}
    \caption{Spline-based relationship between mean RRR and
    the state-dependent DCCA wicket coefficient. The fitted curve illustrates
    nonlinear variation in the pressure--wicket dependence structure.}
    \label{fig:spline}
\end{figure}

Figure~\ref{fig:spline} displays the fitted nonlinear relationship. The
curve suggests a pronounced negative region for approximately moderate RRR
values, followed by a gradual weakening of the negative DCCA coefficient
as RRR increases. The change appears to accelerate beyond roughly the
low-teens range of RRR. This graphical pattern motivates a more formal
investigation of whether the relationship contains a structural breakpoint.

\subsection{Bootstrap assessment of the linear state model}
\label{subsec:bootstrap}

Because the local DCCA coefficients are obtained from contiguous match
blocks of varying lengths and match conditions, sampling uncertainty is
assessed using nonparametric bootstrap resampling. The interaction model
in \eqref{eq:state_interaction_model} is re-estimated over 1,000
bootstrap samples. \\
\indent Table~\ref{tab:bootstrap_results} reports the bootstrap means and 95\%
confidence intervals. The bootstrap interval for mean RRR excludes zero,
$[0.0007,0.0062]$, reinforcing the earlier result that increasing
scoreboard pressure is associated with a weakening of the negative
DCCA wicket coefficient. In contrast, the intervals for innings phase,
mean wickets remaining, and the interaction term include zero in the
bootstrap analysis. The evidence is therefore strongest for a systematic
RRR effect rather than for a stable interaction between RRR and wickets
remaining.

\subsection{Segmented regression}
\label{subsec:segmented}

\begin{figure}[H]
    \centering
    \includegraphics[width=0.60\textwidth]{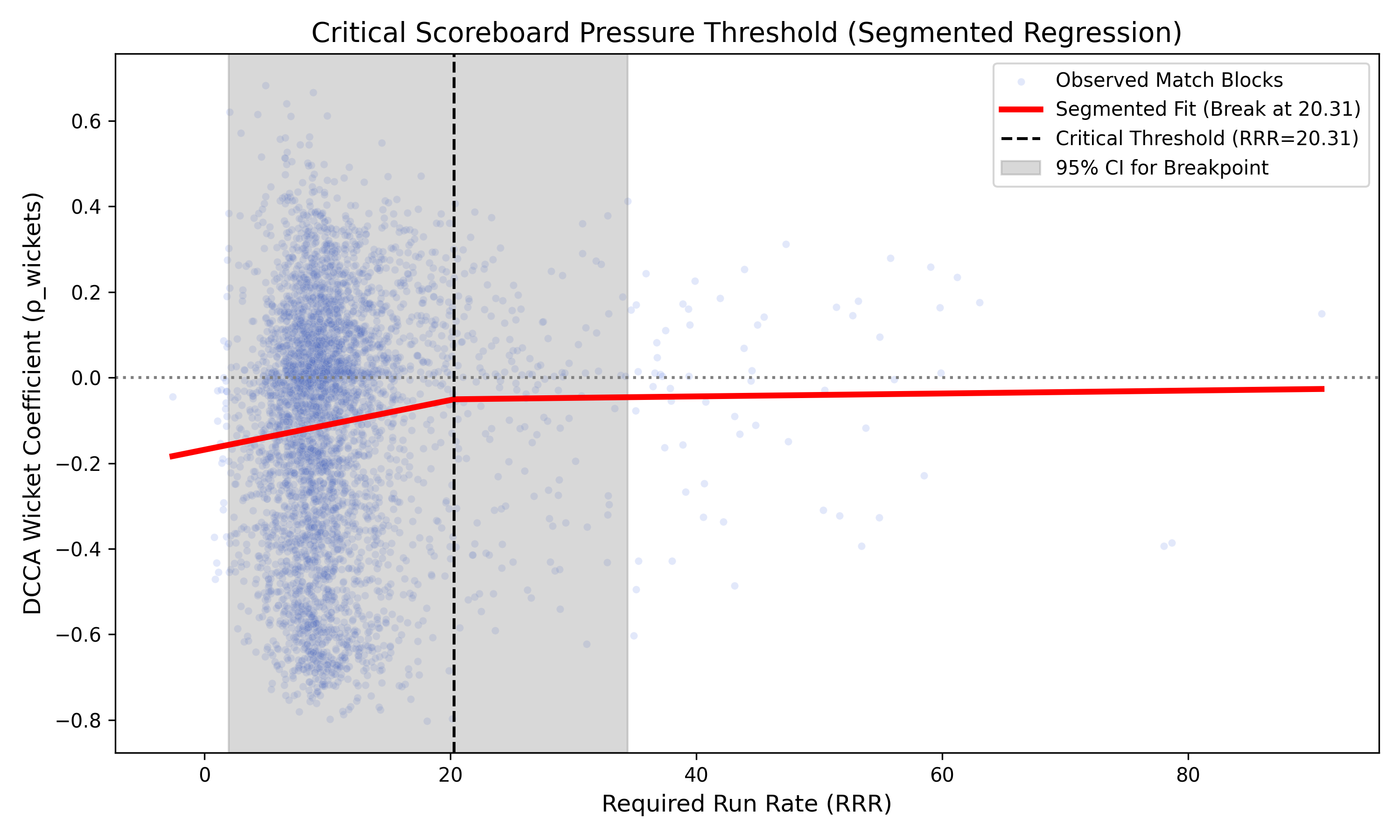}
    \caption{Segmented-regression fit between mean RRR and the
    state-dependent DCCA wicket coefficient. The vertical line denotes the
    estimated breakpoint at $\widehat{c}=20.31$.}
    \label{fig:segmented}
\end{figure}

The spline model is useful for identifying broad nonlinear patterns but
does not directly estimate a transition point. To investigate whether the
relationship changes slope at a particular level of scoreboard pressure,
we fit a continuous segmented regression of the form
\begin{equation}
\rho_{\mathrm{wickets},j}
=
\begin{cases}
\beta_0+\beta_1 R_j+\varepsilon_j,
& R_j<c,\\[2mm]
\beta_0+\beta_1c+\beta_2(R_j-c)+\varepsilon_j,
& R_j\geq c,
\end{cases}
\label{eq:segmented}
\end{equation}
where $R_j=\overline{RRR}_j$ and $c$ denotes the unknown breakpoint. \\
\indent The estimated parameters are reported in
Table~\ref{tab:segmented_results}. The point estimate places the breakpoint at an RRR of approximately
$20.31$. Below this value, the estimated slope is positive
($0.0058$), indicating that the negative DCCA wicket coefficient becomes
progressively less negative as RRR rises. Above the estimated breakpoint,
the fitted slope is close to zero ($0.0003$), suggesting little additional
change in the coefficient at very high levels of RRR. Figure~\ref{fig:segmented} presents the fitted piecewise relationship.

\subsection{Uncertainty in the breakpoint}
\label{subsec:breakpoint_uncertainty}

The estimated breakpoint should be interpreted cautiously. A 1000 sample
nonparametric bootstrap yields the confidence intervals reported in
Table~\ref{tab:breakpoint_ci}.

The confidence interval for the breakpoint is wide, indicating substantial
uncertainty about the precise location of any structural transition.
Moreover, the confidence interval for the difference between the two slopes
contains zero. Hence, although the point estimate and fitted curve suggest
a flattening of the relationship at very high RRR, the available data do
not provide strong statistical evidence for a uniquely identified
breakpoint.

This uncertainty is consistent with the relative sparsity of contiguous
match blocks observed at extremely high RRRs. Hence,
$\widehat{c}=20.31$ is treated as a candidate transition point rather than
as a precisely estimated universal pressure threshold.

\subsection{Model comparison}
\label{subsec:model_comparison}

Finally, the linear, spline, and segmented specifications are compared
using the Akaike Information Criterion (AIC), Bayesian Information
Criterion (BIC), and adjusted $R^2$. The results are presented in
Table~\ref{tab:model_comparison}.

The segmented specification attains the lowest AIC and the largest adjusted
$R^2$, whereas the linear specification is preferred according to BIC.
The differences in overall fit are modest, and the very small adjusted
$R^2$ values indicate that match-state variables explain only a limited
fraction of the total variation in local DCCA coefficients. The comparison
therefore provides some support for nonlinear structure, but not sufficient
evidence to conclude that the segmented model dominates the simpler linear
specification.

Taken together, the nonlinear, bootstrap, and segmented analyses support
a consistent qualitative result: the negative association between
scoreboard pressure and the wicket-related DCCA coefficient weakens as
required run rate increases. The evidence for a specific universal
breakpoint is considerably weaker. The principal empirical finding is
therefore the systematic attenuation of the pressure--wicket dependence,
rather than the precise location of a threshold.

\section{Discussion}
\label{sec:discussion}

The empirical results demonstrate that the relationship between scoreboard
pressure and batting outcomes is inherently state dependent. While the
initial franchise-level DCCA analysis reveals substantial heterogeneity
across teams, a single aggregate coefficient cannot fully characterize the
changing pressure--performance relationship within a run chase. In
particular, the instability of a common wicket-penalty parameter motivates
the transition from a static composure measure to a state-controlled DCCA
framework.

The state-dependent analysis provides the clearest empirical finding of the
study. After controlling for innings phase and remaining batting resources,
the RRR is significantly associated with the local DCCA wicket
coefficient. As RRR increases, the initially negative pressure--wicket
association tends to move toward zero. Bootstrap analysis supports the
stability of this RRR effect, whereas the evidence for separate innings-phase
and RRR--wicket interaction effects is considerably weaker.

The nonlinear analysis further suggests that this attenuation may not occur
uniformly over the entire range of scoreboard pressure. Both the spline and
segmented specifications indicate a possible flattening of the relationship
at very high RRRs. The segmented model identifies a candidate
breakpoint near an RRR of $20.31$; however, the wide bootstrap confidence
interval and the statistically uncertain change in slope imply that this
value should not be interpreted as a universal pressure threshold. The more
robust conclusion is that the dependence structure itself changes with the
severity of the chase.

From a methodological perspective, these findings illustrate an important
advantage of combining DCCA with match-state information. Conventional
aggregate DCCA summarizes dependence over an entire series, whereas the
state-controlled framework permits the dependence structure to evolve with
the underlying competitive environment. This provides a more flexible way
of studying pressure--performance dynamics in event-level sports data,
particularly when the relevant time series are nonstationary and exhibit
long-range dependence.

Finally, the proposed measures should be interpreted as statistical
descriptions of observed match dynamics rather than direct measures of
psychological pressure or player composure. The results establish systematic
changes in the cross-correlation structure of scoreboard pressure, scoring,
and wicket occurrence; they do not by themselves identify the behavioral
or psychological mechanisms responsible for these changes.

\section{Limitations and future directions}
\label{sec:limitations}

Several limitations should be acknowledged. First, the state-dependent DCCA
coefficients are estimated from contiguous match blocks, and their precision
depends on the number and length of observations available within each state.
This is particularly relevant at extreme RRRs, where relatively
few sustained match blocks are observed. Consequently, the estimated
breakpoint should be interpreted as exploratory rather than as a universal
threshold.

Second, the construction of match states requires choices concerning innings
phase, RRR categories, wickets remaining, and minimum block length. Although
these choices provide an interpretable framework for conditioning the DCCA
analysis, alternative state definitions may produce somewhat different
results. Future work could examine the robustness of the findings to these
design choices and develop data-driven approaches for identifying match
states.

Third, the analysis is based on IPL run chases and therefore need not
generalize directly to other competitions or formats of cricket. Validation
using international T20 matches and other domestic leagues would provide an
important robustness assessment.

Finally, the proposed framework identifies statistical dependence between
scoreboard pressure and batting outcomes rather than psychological pressure
itself, and the observed associations should not be given a causal
interpretation. A natural methodological extension would be to develop a
fully state-dependent DCCA procedure in which the cross-correlation structure
is allowed to evolve continuously with the match state, rather than being
estimated within discretely defined blocks.

\section{Concluding remarks}
\label{sec:conclusion}

This study develops a DCCA-based framework for examining the dynamic
relationship between scoreboard pressure and batting outcomes in IPL run
chases. The results show that this dependence cannot be adequately summarized
by a single franchise-level measure. In particular, the state-controlled
analysis indicates that the relationship between RRR and wicket
occurrence changes systematically with the evolving conditions of the chase.

The principal empirical finding is that the initially negative DCCA
pressure--wicket association tends to weaken as the RRR
increases. Nonlinear and segmented analyses provide some evidence of further
attenuation at very high pressure levels, although the estimated breakpoint
near an RRR of $20.31$ is subject to considerable uncertainty and should not
be interpreted as a universal threshold.

Overall, the study demonstrates the usefulness of combining DCCA with
match-state information for analyzing nonstationary and evolving dependence
structures in event-level sports data. The framework provides a foundation
for future work on continuously varying state-dependent DCCA methods and
their application to other teams, competitions, and sporting environments.

\section*{Conflicts of interest}
The authors declare that they have no competing interests.

\section*{Funding}
Neeraj Joshi greatly acknowledges the seed grant support recieved from the Indian Institute of Technology Delhi.

\section*{Data availability}
The data underlying this article are available in Kaggle at {\rm{https://www.kaggle.com/datasets/patrickb1912/ipl-
complete-dataset-20082020}}.

%UNCOMMENT THE BELOW TWO LINES IN CASE YOU NEED NUMBERED FORMAT.
%\bibliographystyle{oup-plain}
%\bibliography{reference}

%UNCOMMENT THE BELOW TWO LINES IN CASE YOU NEED AUTHOR YEAR FORMAT.                       
\bibliographystyle{oup-abbrvnat}
\bibliography{reference}
\newpage

\vspace{5cm}

\newpage
\begin{table}[H]
\centering
\caption{DFA scaling exponents for IPL franchises}
\label{tab:dfa_results}
\begin{tabular}{lrr}
\hline
\textbf{Franchise} & \textbf{No. of Deliveries} & \textbf{$H$} \\
\hline
Mumbai Indians              & 31,437 & 0.5683 \\
Royal Challengers Bangalore & 30,023 & 0.6055 \\
Delhi Capitals              & 29,732 & 0.5881 \\
Kolkata Knight Riders       & 29,514 & 0.5700 \\
Punjab Kings                & 29,479 & 0.5905 \\
Chennai Super Kings         & 28,651 & 0.5786 \\
Rajasthan Royals            & 26,242 & 0.5798 \\
Sunrisers Hyderabad         & 21,843 & 0.6031 \\
Deccan Chargers             &  9,034 & 0.5983 \\
Gujarat Titans              &  5,494 & 0.6034 \\
Pune Warriors               &  5,443 & 0.5298 \\
Lucknow Super Giants        &  5,400 & 0.6042 \\
Gujarat Lions               &  3,566 & 0.5563 \\
Rising Pune Supergiant      &  3,480 & 0.5397 \\
Kochi Tuskers Kerala        &  1,582 & 0.5291 \\
\hline
\end{tabular}
\end{table}

\begin{table}[H]
\centering
\caption{Franchise-level DCCA Composure Index at scale $n=30$}
\label{tab:composure_initial}
\begin{tabular}{lc}
\hline
\textbf{Franchise} & $\boldsymbol{C_i(30)}$ \\
\hline
Chennai Super Kings          & $-0.046$ \\
Royal Challengers Bangalore  & $-0.217$ \\
Kolkata Knight Riders        & $-0.222$ \\
Mumbai Indians               & $-0.273$ \\
\hline
\end{tabular}
\end{table}

\begin{table}[H]
\centering
\caption{State-dependent regression of the DCCA wicket coefficient}
\label{tab:state_base}
\begin{tabular}{lrrrr}
\hline
\textbf{Variable} & \textbf{Estimate} & \textbf{Std. Error}
& $\boldsymbol{t}$ & $\boldsymbol{p}$ \\
\hline
Intercept                & $-0.2425$ & $0.029$ & $-8.314$ & $<0.001$ \\
Death phase              & $-0.0061$ & $0.013$ & $-0.482$ & $0.630$ \\
Early phase              & $-0.0025$ & $0.012$ & $-0.213$ & $0.831$ \\
Mean RRR                 & $ 0.0054$ & $0.001$ & $ 6.486$ & $<0.001$ \\
Mean wickets remaining   & $ 0.0108$ & $0.003$ & $ 3.277$ & $0.001$ \\
\hline
\end{tabular}
\end{table}

\begin{table}[H]
\centering
\caption{State-dependent regression with RRR--wickets interaction}
\label{tab:state_interaction}
\begin{tabular}{lrrrr}
\hline
\textbf{Variable} & \textbf{Estimate} & \textbf{Std. Error}
& $\boldsymbol{t}$ & $\boldsymbol{p}$ \\
\hline
Intercept                   & $-0.2209$ & $0.032$ & $-6.852$ & $<0.001$ \\
Death phase                 & $-0.0057$ & $0.013$ & $-0.451$ & $0.652$ \\
Early phase                 & $-0.0005$ & $0.012$ & $-0.044$ & $0.965$ \\
Mean RRR                    & $ 0.0034$ & $0.002$ & $ 2.261$ & $0.024$ \\
Mean wickets remaining      & $ 0.0057$ & $0.005$ & $ 1.219$ & $0.223$ \\
RRR $\times$ wickets remaining
                              & $ 0.0005$ & $0.000$ & $ 1.572$ & $0.116$ \\
\hline
\end{tabular}
\end{table}

\begin{table}[H]
\centering
\caption{Spline regression for the state-dependent DCCA wicket coefficient}
\label{tab:spline_results}
\begin{tabular}{lrrrr}
\hline
\textbf{Variable} & \textbf{Estimate} & \textbf{Std. Error}
& $\boldsymbol{t}$ & $\boldsymbol{p}$ \\
\hline
Intercept                    & $-0.1024$ & $0.127$ & $-0.808$ & $0.419$ \\
$B_1(\mathrm{RRR})$          & $-0.2309$ & $0.140$ & $-1.647$ & $0.100$ \\
$B_2(\mathrm{RRR})$          & $ 0.2298$ & $0.117$ & $ 1.969$ & $0.049$ \\
$B_3(\mathrm{RRR})$          & $-0.0493$ & $0.228$ & $-0.217$ & $0.829$ \\
$B_4(\mathrm{RRR})$          & $-0.0107$ & $0.244$ & $-0.044$ & $0.965$ \\
Mean wickets remaining       & $ 0.0151$ & $0.003$ & $ 5.580$ & $<0.001$ \\
\hline
\end{tabular}
\end{table}

\begin{table}[H]
\centering
\caption{Bootstrap estimates for the state-dependent interaction model}
\label{tab:bootstrap_results}
\begin{tabular}{lrrrr}
\hline
\textbf{Variable} & \textbf{Mean Estimate} & \textbf{Std. Error}
& \textbf{95\% CI Lower} & \textbf{95\% CI Upper} \\
\hline
Intercept                     & $-0.2230$ & $0.0316$ & $-0.2850$ & $-0.1586$ \\
Death phase                   & $-0.0058$ & $0.0119$ & $-0.0282$ & $ 0.0163$ \\
Early phase                   & $-0.0006$ & $0.0120$ & $-0.0238$ & $ 0.0236$ \\
Mean RRR                      & $ 0.0035$ & $0.0015$ & $ 0.0007$ & $ 0.0062$ \\
Mean wickets remaining        & $ 0.0059$ & $0.0045$ & $-0.0037$ & $ 0.0143$ \\
RRR $\times$ wickets remaining
                               & $ 0.0005$ & $0.0003$ & $-0.0001$ & $ 0.0011$ \\
\hline
\end{tabular}
\end{table}

\begin{table}[H]
\centering
\caption{Segmented-regression parameter estimates}
\label{tab:segmented_results}
\begin{tabular}{lr}
\hline
\textbf{Parameter} & \textbf{Estimate} \\
\hline
Breakpoint, $\hat{c}$                  & $20.3142$ \\
Slope before breakpoint, $\hat{\beta}_1$ & $0.0058$ \\
Slope after breakpoint, $\hat{\beta}_2$  & $0.0003$ \\
Slope difference, $\hat{\beta}_2-\hat{\beta}_1$
                                        & $-0.0055$ \\
\hline
\end{tabular}
\end{table}

\begin{table}[H]
\centering
\caption{Bootstrap uncertainty for the segmented regression}
\label{tab:breakpoint_ci}
\begin{tabular}{lcc}
\hline
\textbf{Quantity} & \textbf{95\% CI Lower} & \textbf{95\% CI Upper} \\
\hline
Breakpoint $c$                  & $1.9597$  & $34.4198$ \\
Difference in slopes            & $-0.0121$ & $0.0116$ \\
\hline
\end{tabular}
\end{table}

\begin{table}[H]
\centering
\caption{Comparison of linear, spline, and segmented specifications}
\label{tab:model_comparison}
\begin{tabular}{lrrrr}
\hline
\textbf{Model} & \textbf{Parameters} & \textbf{AIC}
& \textbf{BIC} & \textbf{Adjusted $R^2$} \\
\hline
Linear             & 3 & $-10747.99$ & $-10728.91$ & $0.0048$ \\
Spline             & 6 & $-10747.47$ & $-10709.32$ & $0.0053$ \\
Segmented          & 5 & $-10750.88$ & $-10719.09$ & $0.0059$ \\
\hline
\end{tabular}
\end{table}

\end{document}